\documentclass[final,3p,times]{elsarticle}
\usepackage{amssymb,amsmath}
\usepackage{graphicx}
\usepackage{float,booktabs}
\journal{Journal of Subatomic Particles and Cosmology}
\graphicspath{{figures/}}
\begin{document}
\begin{frontmatter}
\title{Impact of Individual Astrophysical Constraints on Bayesian Inference of Bosonic Dark Matter in Neutron Stars}
\author[uwr]{Davood Rafiei Karkevandi\corref{cor1}}
\ead{davood.rafiei@uwr.edu.pl}
\author[yer]{Alexander Ayriyan}
\cortext[cor1]{Corresponding author.}
\affiliation[uwr]{organization={Institute of Theoretical Physics, University of Wroc\l aw},city={Wroc\l aw},postcode={50-204},country={Poland}}
\affiliation[yer]{organization={Alikhanyan National Science Laboratory (Yerevan Institute of Physics)},city={Yerevan},postcode={0036},country={Armenia}}
\begin{abstract}
We investigate how individual astrophysical constraints shape the inferred properties of self-interacting bosonic dark matter (DM) in neutron stars and how DM affects the inference of the nuclear symmetry-energy slope $L_{\rm sym}$ and skewness parameter $Q_{\rm sat}$. Extending our previous Bayesian analysis over a set of covariant density-functional equations of state (EOSs), we separately examine four NICER pulsar mass--radius measurements from the Amsterdam and Maryland/Illinois analyses and the GW170817 tidal-deformability constraint. The inferred boson mass shows generally similar trends between the two NICER analyses, except for PSR J0437$-$4715. The combined boson-mass posteriors peak at 300--330 MeV, while the self-interaction coupling remains broadly distributed. The inferred DM mass fraction exhibits pronounced source and dataset dependence, particularly for PSR J0437$-$4715. Including DM shifts the combined $Q_{\rm sat}$ posteriors toward nonnegative values, with PSR J0740+6620 yielding the largest individual reduction in $p(Q_{\rm sat}<0)$ in both NICER analyses. For $L_{\rm sym}$, DM also reduces the posterior probability of its lowest sampled value for all individual constraints, most notably for GW170817, whereas the opposite trend emerges only in the combined Amsterdam analysis.
\end{abstract}
\end{frontmatter}

\section{Introduction}

Neutron stars (NSs) are natural laboratories for dark matter (DM). DM may accumulate through capture or accretion \cite{Rafiei2022,MG16,Rafiei2024} or be produced in dense matter \cite{NeutronConversion,ShahrbafAA}. When coupled to baryonic matter only through gravity, DM may form cores inside NSs or halos surrounding them, modifying stellar masses, radii, tidal responses, and X-ray pulse profiles \cite{Rafiei2022,MG16,Rafiei2024,Shakeri2024}, with complementary signatures in oscillations and thermal evolution \cite{Shahrbaf2026,Issifu2026}. Here, we extend our previous Bayesian study \cite{PRD} to assess the impact of individual astrophysical constraints on the inference of dark-sector and nuclear EOS parameters.

\section{Model and Bayesian analysis}
We adopt 27 DDME2-based covariant density-functional (CDF) EOSs \cite{LiSedrakian}, with $L_{\rm sym}=30,50,70$ MeV and $Q_{\rm sat}=-600$ to $1000$ MeV (200 MeV steps). Bosonic DM is modeled as a complex scalar field with a repulsive quartic self-interaction \cite{Colpi,Rafiei2022}. We solve the two-fluid TOV equations with gravity-only coupling \cite{PRD}, scanning the boson mass $m_\chi=100$--$1000$ MeV, the dimensionless coupling $\lambda=0.1$--$12.5$, and the DM mass fraction $F_\chi=1$--$20\%$ of the total gravitational mass (24,200 equally weighted triplets per EOS).

We use NICER mass--radius measurements for J0030+0451, J0740+6620, J0437$-$4715, and J0614$-$3329 from Amsterdam \cite{Kini,Salmi,Choudhury,Mauviard} and Maryland/Illinois \cite{Miller19,Dittmann,Miller26,MillerJ0614}, and low-spin GW170817 tidal data \cite{GWdata}. Following Ref.~\cite{PRD}, we evaluate each effective likelihood separately and multiply them in the joint analysis, assuming conditional independence and common dark-sector parameters, including an effective $F_\chi$. The two NICER analyses are treated separately. With equal EOS priors, the joint nuclear posterior for data $D$ is
\begin{equation}
 w_i(D)\equiv p(E_i\mid D)=\frac{Z_i(D)}{\sum_{j=1}^{27} Z_j(D)},
 \label{eq:weights}
\end{equation}
where $Z_i$ is the prior-averaged likelihood for EOS $E_i$. The dark-sector posteriors are obtained by Bayesian model averaging over all 27 baryonic EOSs using these evidence-based weights. The no-DM calculation uses the same nuclear ensemble and likelihood prescription. Full model and inference details are given in Ref.~\cite{PRD}.

\begin{figure}[H]
\centering
\includegraphics[width=\linewidth]{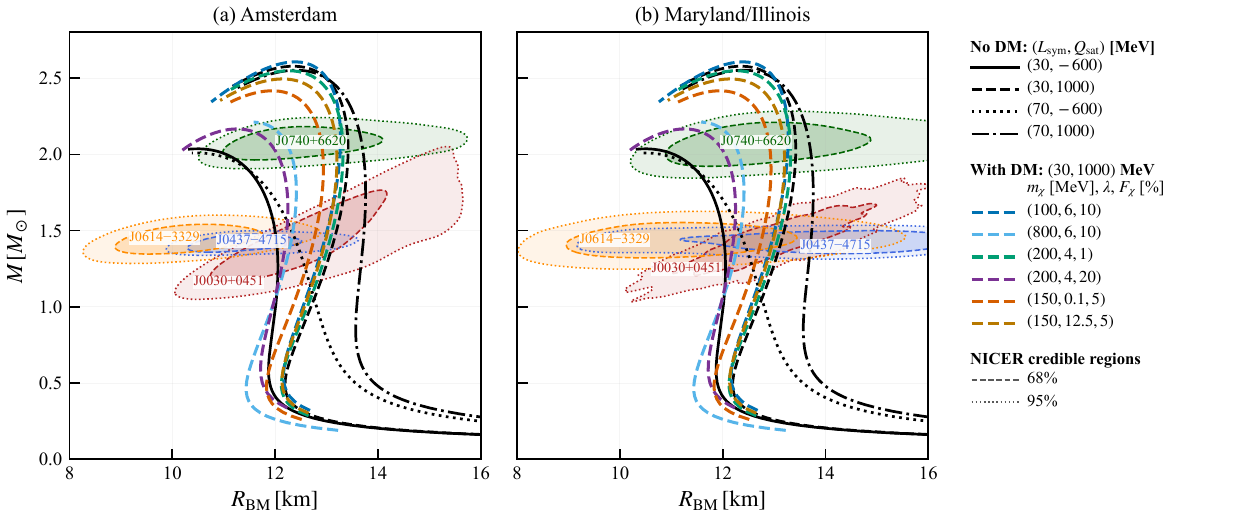}
\caption{Mass--baryonic-radius relations for four purely baryonic EOSs (black) and six DM-admixed sequences (colored dashed curves), the latter with $L_{\rm sym}=30$ MeV and $Q_{\rm sat}=1000$ MeV. Each colored pair varies one dark-sector parameter while fixing the other two. The panels show the 68\% and 95\% NICER credible regions from the Amsterdam (left) and Maryland/Illinois (right) analyses.}
\label{fig:mr}
\end{figure}
Fig.~\ref{fig:mr} compares purely baryonic sequences with varying $L_{\rm sym}$ and $Q_{\rm sat}$ and DM-admixed sequences with fixed nuclear parameters and varying dark-sector parameters. Larger $Q_{\rm sat}$ supports higher maximum masses, while larger $L_{\rm sym}$ generally increases stellar radii. Increasing $m_\chi$ favors dark-core formation, generally reducing $M_{\rm max}$ and the baryonic radius ($R_{\rm BM}$). Larger $F_\chi$ enhances the effects of either the dark core or halo, depending on the dark-sector EOS. In contrast, increasing  $\lambda$ provides additional repulsive pressure, favoring extended dark halos. Dark cores generally reduce the baryonic radius and maximum mass, whereas extended dark halos increase the outermost radius and can also increase the maximum mass \cite{Rafiei2022,MG16,Rafiei2024,PRD}.

\section{Constraints on bosonic dark matter}

\begin{figure}[H]
\centering
\includegraphics[width=\linewidth]{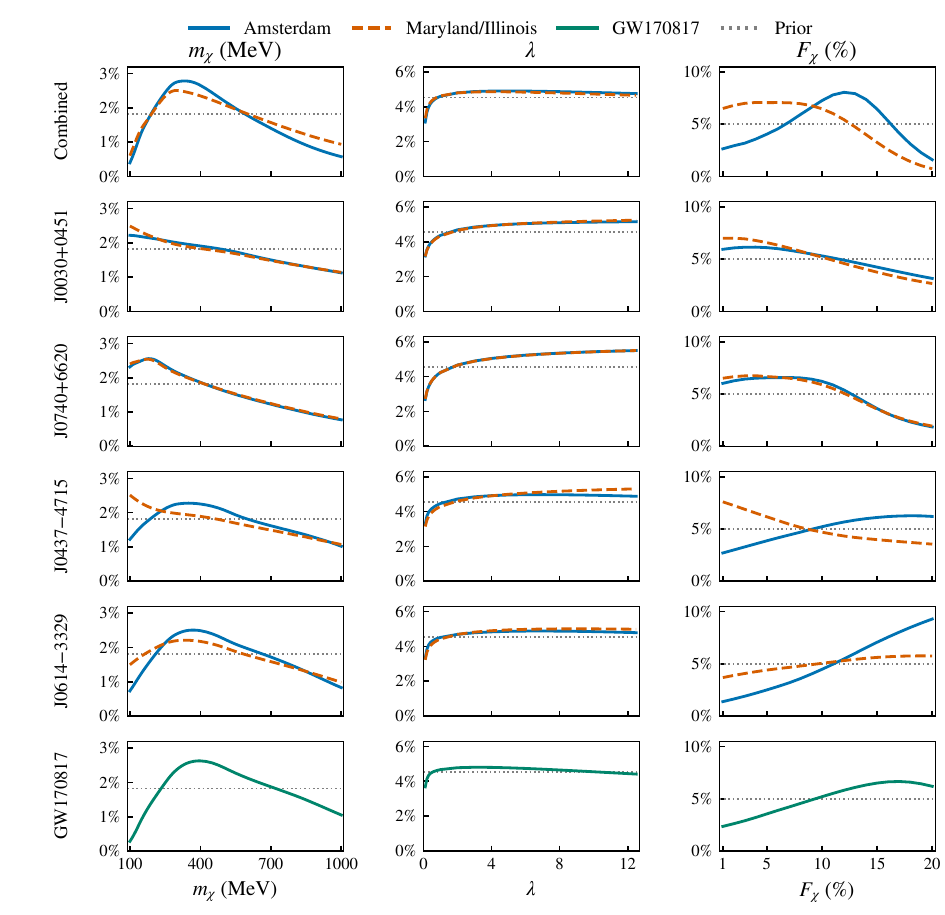}
\caption{Evidence-weighted one-dimensional posterior probabilities of $m_\chi$, $\lambda$, and $F_\chi$ for the combined data (first row) and individual observational constraints (remaining rows). The Amsterdam and Maryland/Illinois NICER analyses are treated separately; GW170817 is common to both. Dotted gray lines indicate the discrete prior.}
\label{fig:dm}
\end{figure}

Fig.~\ref{fig:dm} shows the evidence-weighted posterior probabilities (in percent) of $m_\chi$, $\lambda$, and $F_\chi$, each marginalized over the other dark-sector parameters, for the combined and individual astrophysical constraints. The first row reproduces the combined results reported in Ref.~\cite{PRD}. The marginal modes are $m_\chi=330$ MeV, $\lambda=5$, and $F_\chi=12\%$ for Amsterdam and $m_\chi=300$ MeV, $\lambda=4$, and $F_\chi=4\%$ for Maryland/Illinois. While the boson-mass posteriors are similar and the coupling remains broadly distributed, Amsterdam assigns greater probability to larger DM fractions, with 54.1\% for $F_\chi>10\%$, compared with 31.2\% for Maryland/Illinois.

The individual posteriors reveal distinct preferences. For J0030+0451 and J0740+6620, both NICER analyses favor relatively light bosons and smaller DM fractions. The mass modes for J0030+0451 are at the lower sampled boundary (100 MeV); for J0740+6620, they are 180 and 170 MeV (Amsterdam and Maryland/Illinois, respectively). In both cases, the coupling modes reach the upper sampled boundary, $\lambda=12.5$.

J0437$-$4715 displays the strongest contrast between the NICER analyses: the mass and fraction modes are 350 MeV and 18\% for Amsterdam, compared with 100 MeV and 1\% for Maryland/Illinois. For this pulsar, Amsterdam again assigns greater probability to larger DM fractions, with 60.2\% for $F_\chi>10\%$, compared with 39.6\% for Maryland/Illinois. For J0614$-$3329, both analyses favor intermediate boson masses (370 and 340 MeV) and larger fractions (20\% and 19\%), respectively. The Amsterdam fraction mode lies at the upper grid boundary. GW170817 alone favors an intermediate boson mass of 400 MeV and a DM mass fraction mode of 17\%, with a posterior probability of 62.7\% for $F_\chi>10\%$.
The inferred DM parameters depend on the observational constraints, EOS family, effective likelihoods, priors, and common-fraction assumption. In particular, the bosonic EOS depends on $m_\chi$ and $\lambda$ through $\lambda/m_\chi^4$ \cite{PRD}, so their separate posteriors are prior dependent.

\section{Impact on the inferred nuclear EOS}

\begin{figure}[H]
\centering
\includegraphics[width=0.88\linewidth]{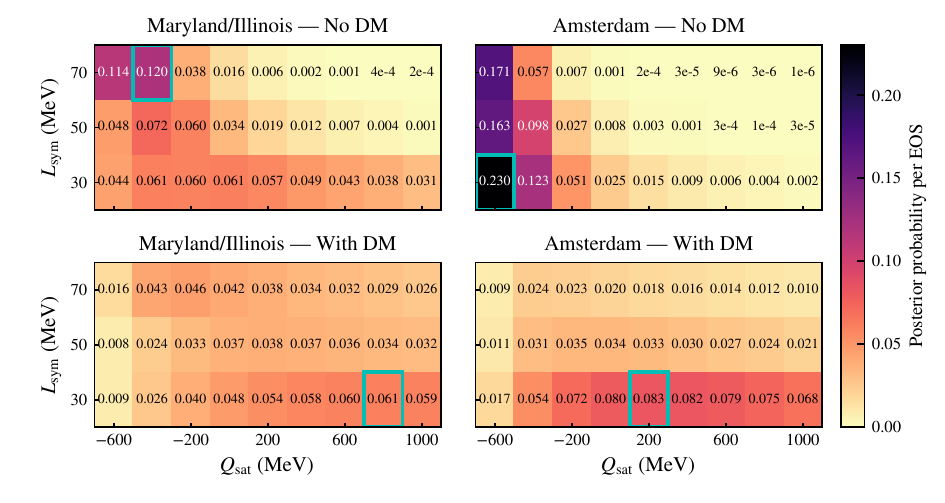}
\caption{Joint discrete posterior probabilities for the 27 baryonic EOSs, using the combined Maryland/Illinois (left) and Amsterdam (right) data, without DM (top) and with bosonic DM marginalized over the dark sector (bottom). Each cell corresponds to an actual sampled EOS (values rounded for display); the turquoise outline indicates the maximum-probability EOS in each panel. The color scale is common to all panels.}
\label{fig:joint}
\end{figure}

Fig.~\ref{fig:joint} shows the joint posterior probabilities of $L_{\rm sym}$ and $Q_{\rm sat}$ for the 27 baryonic EOSs, with and without bosonic DM, using the combined constraints for each NICER analysis. Including DM shifts the most probable $(L_{\rm sym},Q_{\rm sat})$ pair from $(30,-600)$ to $(30,200)$ MeV for Amsterdam and from $(70,-400)$ to $(30,800)$ MeV for Maryland/Illinois. Larger $Q_{\rm sat}$ favors a stiffer high-density baryonic EOS, which can compensate for the compactifying effect of dark cores. The maximum posterior probability assigned to a single EOS decreases from 23.0\% to 8.3\% for Amsterdam and from 12.0\% to 6.1\% for Maryland/Illinois, indicating reduced posterior concentration at the most probable EOS.

\begin{table}[H]
\centering
\caption{Most and least probable nuclear EOSs for each observational constraint and the combined data, without and with bosonic DM. Each entry gives the pair $(L_{\rm sym},Q_{\rm sat})$ in MeV, selected by maximizing or minimizing the joint discrete posterior over the 27 sampled EOSs. A and M/I denote Amsterdam and Maryland/Illinois. These extrema are not exclusion limits.}
\label{tab:joint_modes}
\small
\setlength{\tabcolsep}{6pt}
\begin{tabular}{llcccc}
\toprule
 & & \multicolumn{2}{c}{No DM} & \multicolumn{2}{c}{With bosonic DM} \\
\cmidrule(lr){3-4}\cmidrule(lr){5-6}
Constraint & Data & Most probable & Least probable & Most probable & Least probable \\
\midrule
Combined & M/I & $(70,-400)$ & $(70,1000)$ & $(30,800)$ & $(50,-600)$ \\
Combined & A & $(30,-600)$ & $(70,1000)$ & $(30,200)$ & $(70,-600)$ \\
J0030 & M/I & $(30,1000)$ & $(30,-600)$ & $(30,1000)$ & $(30,-600)$ \\
J0030 & A & $(70,-600)$ & $(70,1000)$ & $(30,1000)$ & $(30,-600)$ \\
J0740 & M/I & $(70,-400)$ & $(70,1000)$ & $(70,200)$ & $(50,-600)$ \\
J0740 & A & $(70,-400)$ & $(70,1000)$ & $(70,0)$ & $(50,-600)$ \\
J0437 & M/I & $(70,1000)$ & $(30,-600)$ & $(70,1000)$ & $(30,-400)$ \\
J0437 & A & $(50,-600)$ & $(70,1000)$ & $(70,-600)$ & $(70,1000)$ \\
J0614 & M/I & $(70,-600)$ & $(70,1000)$ & $(70,-600)$ & $(70,1000)$ \\
J0614 & A & $(30,-600)$ & $(70,1000)$ & $(70,-600)$ & $(70,1000)$ \\
GW170817 & Shared & $(30,-600)$ & $(70,1000)$ & $(30,-600)$ & $(70,1000)$ \\
\bottomrule
\end{tabular}
\end{table}

Table~\ref{tab:joint_modes} extends the joint analysis to individual constraints by identifying the most and least probable EOSs. Including DM changes the most probable EOS for all four pulsars in the Amsterdam analysis, but only for J0740+6620 in the Maryland/Illinois analysis. For J0740+6620, the modal EOS shifts from $Q_{\rm sat}=-400$ MeV to 0 and 200 MeV, respectively, at fixed $L_{\rm sym}=70$ MeV. The increased high-density stiffness can compensate for a dark-core-induced reduction in the maximum mass. For J0437$-$4715 and J0614$-$3329 in the Amsterdam analysis, DM instead shifts the most probable EOS toward larger $L_{\rm sym}$, favoring larger baryonic radii. GW170817 retains both extrema. EOS preferences are weak for J0030+0451 and the Maryland/Illinois analysis of J0437$-$4715.

\begin{figure}[H]
\centering
\includegraphics[width=0.95\linewidth]{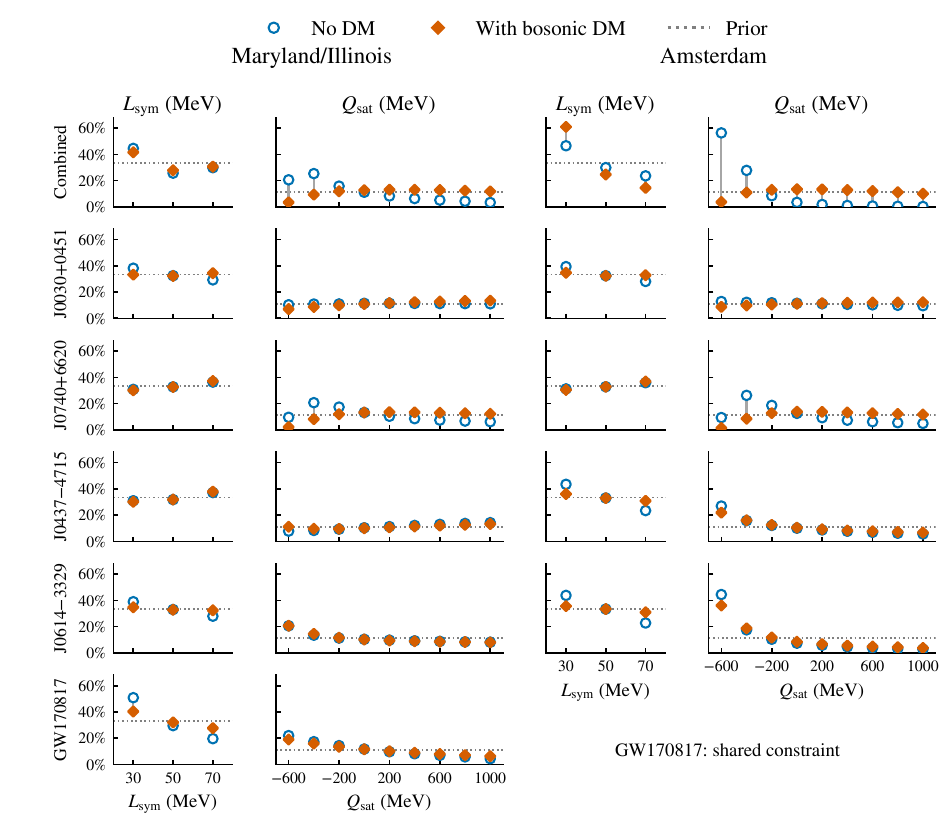}
\caption{Marginalized discrete posterior probabilities of $L_{\rm sym}$ and $Q_{\rm sat}$ for combined and individual observational constraints. Open circles denote purely baryonic stars and filled diamonds denote results with bosonic DM. Vertical segments connect only the two probabilities at the same sampled nuclear parameter value. Dotted lines indicate the respective uniform discrete priors. GW170817 is shown once because it is common to both NICER analyses.}
\label{fig:nuclear}
\end{figure}

Fig.~\ref{fig:nuclear} shows the corresponding one-dimensional posterior probabilities of $L_{\rm sym}$ and $Q_{\rm sat}$ for the combined and individual constraints, obtained by marginalizing over the other nuclear parameter. The most probable EOS in Fig.~\ref{fig:joint} does not necessarily coincide with the modes of these marginalized distributions. For example, with DM, the combined Maryland/Illinois analysis favors $(30,800)$ MeV in the joint posterior, whereas the marginalized $Q_{\rm sat}$ posterior peaks at 200 MeV.

For the combined constraints (first row of Fig.~\ref{fig:nuclear}), including DM reduces $p(Q_{\rm sat}<0)$ from 92.5\% to 27.5\% for Amsterdam and from 61.7\% to 24.5\% for Maryland/Illinois, in agreement with Fig.~12 of Ref.~\cite{PRD}. The corresponding marginalized modes shift from $-600$ to 0 MeV and from $-400$ to 200 MeV, respectively. Within the adopted CDF family, this shift indicates that compact stellar configurations can be accommodated with stiffer high-density baryonic EOSs when DM is included.

Among the individual constraints, J0740+6620 exhibits the largest reduction in $p(Q_{\rm sat}<0)$, from 54.3\% to 22.6\% for Amsterdam and from 47.7\% to 22.1\% for Maryland/Illinois. In contrast, for J0437$-$4715 and J0614$-$3329, this probability decreases for Amsterdam but increases slightly for Maryland/Illinois. For all individual constraints, DM decreases the probability of $L_{\rm sym}=30$ MeV and increases that of 70 MeV. Larger $L_{\rm sym}$ can compensate for dark-core-induced radius reductions. GW170817 yields the largest decrease in $p(L_{\rm sym}=30~\mathrm{MeV})$, from 50.8\% to 40.3\%. The combined Maryland/Illinois analysis follows this trend, whereas for Amsterdam the probability increases from 46.5\% to 60.9\%. This reversal illustrates how correlations between nuclear and dark-sector parameters can lead to different EOS preferences when all observational constraints are imposed simultaneously.

\section{Conclusions}
We have extended Ref.~\cite{PRD} by examining how individual astrophysical constraints affect the inferred bosonic-DM and nuclear EOS parameters. J0030+0451 and J0740+6620 favor relatively small DM fractions, while J0614$-$3329 and GW170817 favor larger fractions. J0437$-$4715 exhibits pronounced sensitivity to the adopted NICER analysis. Including DM shifts the combined $Q_{\rm sat}$ posteriors toward nonnegative values, with J0740+6620 yielding the largest individual reduction in $p(Q_{\rm sat}<0)$. The opposite trend in $L_{\rm sym}$ for combined Amsterdam relative to individual constraints highlights the importance of joint inference. These findings are conditional on the chosen CDF ensemble, bosonic-DM model, sampled priors, effective likelihoods, and common-fraction assumption; they do not establish the presence of DM. 
\section*{Acknowledgments}
D. R. K. acknowledges NCN Grants No. \mbox{2023/51/B/ST9/02798} and No. \mbox{2023/48/C/ST2/00297} (SONATINA 7), and the hospitality of Profs. Emiko Hiyama and Makoto Oka at the RIKEN Nishina Center, Japan. 

\end{document}